\documentclass[aps,prl,reprint,groupedaddress,nofootinbib,floatfix,longbibliography]{revtex4-2}
\usepackage{amsmath,amssymb,graphicx,microtype}
\usepackage[hidelinks]{hyperref}
\hypersetup{pdftitle={The Quantum Limit for Learning a Fourier Component of Random Displacements},
   pdfauthor={Anthony Polloreno and Graeme Smith}}
\newcommand{\E}{\mathbb{E}}
\newcommand{\cA}{\mathcal{A}}

\newcommand{\dd}{\mathrm{d}}
\newcommand{\ee}{\mathrm{e}}
\newcommand{\Var}{\operatorname{Var}}
\newcommand{\Tr}{\operatorname{Tr}}

\begin{document}
\title{The Quantum Limit for Learning a Fourier Component of Random Displacements}
\author{Anthony Polloreno}\email{ampolloreno@gmail.com}
\author{Graeme Smith}
\affiliation{Department of Applied Mathematics and Institute for Quantum Computing, University of Waterloo, 200 University Avenue West, Waterloo, Ontario, N2L 3G1, Canada}
\begin{abstract}
The reported exponential advantage of a qubit echo in sensing random displacements depends on how photons are counted. At a prescribed Fourier frequency $k$, a Gaussian sensor averaging $k$ photons per trial can match the echo's linear scaling by squeezing strongly on a fraction of trials. At high frequency and high accuracy, three interfering momentum packets attain the quantum minimax mean squared error. Fresh Gaussian probes and Gaussian measurements incur $\mathrm{e}/2$ times this error even with feedback. At fixed confidence, a collective readout saves a larger factor in trials.
\end{abstract}
\maketitle
\raggedbottom

Random displacements wash out an oscillator's fringes. A position shift $X$ advances the phase of a fringe of spatial frequency $k$ by $kX$. Averaging over the displacement law $P$ multiplies its complex amplitude by
\begin{equation}
 \lambda=\lambda_P(k)=\E_P\ee^{ikX}.
 \label{eq:target}
\end{equation}
We fix the quadrature and $k>0$ before taking data. Other sensing tasks defer one or both choices~\cite{Oh2024,Liu2025,Cotler2026,Kannan2026}.

\begin{figure}[t]
\centering
\includegraphics[width=.95\columnwidth]{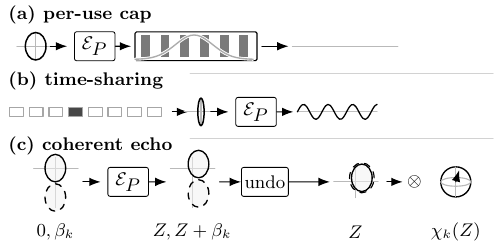}
\caption{Three ways to average $k$ photons. (a) Equal squeezing. (b) Strong squeezing on a fraction $8/k$ of trials. (c) Reversing a qubit-controlled momentum shift $\beta_k=(0,-k)$ after displacement $Z$ imprints $\chi_k(Z)=\ee^{ikX}$ on the qubit.}
\label{fig:strategies}
\end{figure}

Kannan \emph{et al.}~\cite{Kannan2026} report an exponential reduction in trial count when a qubit is added to a Gaussian sensor [Fig.~\ref{fig:strategies}(c)]. Their Theorem~E.3 caps the mean photon number of each selected Gaussian preparation, including ancillas. For the echo in Appendix~F.2, the cap applies to the whole superposition. With a cap of $k$ photons, one branch has mean $k^2/2$ and weight $2/k$ in our units.

We argue that to attribute the gap to the qubit alone is to compare apples and oranges. The cap restricts classical fluctuations in preparation energy while permitting coherent fluctuations of the same resource. What if both sensors average $k$ photons per trial? For $k\ge8$, a Gaussian sensor can prepare squeezed vacuum of mean photon number $k^2/8$ with probability $8/k$ and send vacuum otherwise. At $k=64$, the squeezed setting has mean 512 and probability $1/8$ [Fig.~\ref{fig:strategies}(b)]. At fixed accuracy and confidence, the Gaussian trial count drops from order $\ee^{k/8}$ to order $k$, matching the echo's scaling.

\textit{Minimax error}---Each trial draws $Z=(X,P')$ independently from $P$ on $\mathbb R^2$ and applies $D(Z)=\ee^{i(P'\hat Q-X\hat P)}$, with $[\hat Q,\hat P]=i$. For $N$ trials we impose~\cite{Wilde2020Amortized,Huang2026Discrimination}
\begin{equation}
 \sum_{j=1}^N\Tr(\rho_j^P\hat n)\leq N\bar E
 \quad\text{for every }P,
 \label{eq:budget}
\end{equation}
where $\hat n=(\hat Q^2+\hat P^2-1)/2$ and $\rho_j^P$ averages the incident signal state over settings and past outcomes. We count vacuum trials and repeated passes, excluding controls and the work of preparation and readout.

To quantify the remaining advantage, we minimize the worst-case mean squared error $\sup_P\E_P|\hat\lambda-\lambda|^2$ for two classes of sensors. A Gaussian sensor chooses a fresh Gaussian probe and a Gaussian measurement on each trial~\cite{Weedbrook2012}. We allow randomization and classical feedback. Counting equal-frequency idlers leaves the minimax error $R_{\rm G}$ unchanged.

Unrestricted sensors may use arbitrary probes, ancillas, quantum memory and joint measurements. Write $R_{\rm all}$ for their minimax error. Set $h=\bar E/k^2$ and $S=Nh$. As $k,S\to\infty$ with $1\le\bar E=o(k^2)$, we find
\begin{equation}
 S R_{\rm G}\to\frac{\ee}{8},\qquad S R_{\rm all}\to\frac14.
 \label{eq:risk}
\end{equation}
Thus $R_{\rm G}/R_{\rm all}\to\ee/2$. Three interfering momentum packets attain the quantum limit, reducing the error by $1-2/\ee\approx26\%$. Both limits hold for position shifts alone.

\textit{Fringe contrast}---Position readout suffices in both cases. For a probe with $m=\langle\ee^{ik\hat Q}\rangle$, the measured position $Y$ satisfies $\E\ee^{ikY}=m\lambda$. Averaging $\ee^{ikY}/m$ over $n$ independent trials gives~\cite{Delaigle2008,Oh2024,Baiju2026}
\begin{equation}
 \E_P|\hat\lambda-\lambda|^2=\frac{1-|m\lambda|^2}{n|m|^2}.
 \label{eq:contrast}
\end{equation}
The worst case for this estimator is $\lambda=0$. Its error then equals the reciprocal of the total squared contrast $n|m|^2$.

\begin{figure}[t]
\centering
\includegraphics[width=\columnwidth]{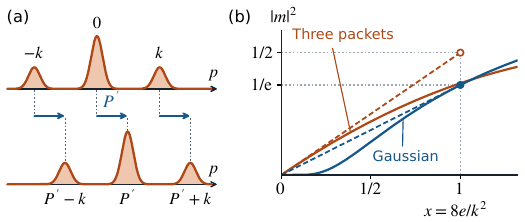}
\caption{(a) Momentum amplitude $|\tilde\psi(p)|$ before and after a kick $P'$, shown schematically at $x=1$. (b) Limiting squared contrast. The dashed lines have slopes $1/2$ and $1/\ee$. The open circle lies on the tangent at the origin.}
\label{fig:geometry}
\end{figure}

Homodyne detection on squeezed vacuum of mean photon number $e$ adds Gaussian noise to $X$ with variance $\nu_e$, where
\begin{equation}
 \nu_e=\frac{1}{2(\sqrt{e+1}+\sqrt e)^2},\qquad
 |m|^2=\ee^{-k^2\nu_e}.
 \label{eq:stat}
\end{equation}
Heterodyne detection adds another $1/2$ to the variance~\cite{Pan2026}. At fixed scaled energy $x=8e/k^2>0$, the homodyne squared contrast tends to $\exp(-1/x)$ [Fig.~\ref{fig:geometry}(b)]. The slope from the origin measures squared contrast per unit of scaled energy. It peaks at $x=1$, so we set $e=k^2/8$ on $\lfloor8S\rfloor$ preselected trials and ignore vacuum readings~\cite{Combes2014}. Even $N$ vacuum trials contribute only $N\ee^{-k^2/2}=o(S)$ for $\bar E\ge1$.

To obtain the second curve, superpose vacuum with two copies shifted by $\pm k$ in momentum [Fig.~\ref{fig:geometry}(a)]. The shifts multiply the wave function by $\ee^{\pm ikq}$, giving
\begin{equation}
 \psi(q)=\sqrt{g(q)/C}\,[1+2\sqrt h\cos(kq)]
 \label{eq:probe}
\end{equation}
where $g(q)=\ee^{-q^2}/\sqrt\pi$ and $C\ge1$ normalizes the state. Applying $(\partial_q+q)/\sqrt2$ gives a mean photon number $e=\bar E(1-\ee^{-k^2})/C$.

At fixed $h$, the packets separate as $k$ grows. Then $C\to1+2h$ and $x\to8h/(1+2h)$. Each side packet of limiting weight $x/8$ interferes with the central packet of weight $1-x/4$ at frequency $k$. The amplitudes add, giving $|m|^2\to4(x/8)(1-x/4)$. A mixture would leave the position density $g$ unchanged.

The best slope, $1/2$, now occurs at the origin. Integrating Eq.~\eqref{eq:probe} gives $Cm=2\sqrt h+O(\ee^{-k^2/4})$ uniformly for $h\le1$. As $h\to0$, $h\ge k^{-2}$ and $C\to1$ imply $m\sim2\sqrt h$. Using all $N$ trials and dividing by the exact $m$ gives total squared contrast $\sim4S$, compared with $\sim8S/\ee$ for squeezing. Their ratio is $\ee/2$.

\textit{Qubit echo}---Following Ref.~\cite{Kannan2026}, modulate the standard bivariate normal density $g_1$ by a fringe of strength $\theta$. With $c_k=\ee^{-k^2/2}$,
\begin{equation}
 P_\theta=g_1(1+\theta h_k),\quad
 h_k=\frac{\cos(kX)-c_k}{1+c_k},\quad |\theta|\leq1.
 \label{eq:fringe}
\end{equation}
Only $\Re\lambda$ varies with $\theta$. Let $\cA_k(e)$ be the largest Fisher information at $\theta=0$ for one Gaussian setting of energy $e$. At fixed $x=8e/k^2>0$, Eq.~\eqref{eq:afi} with $L=1$ gives
\[
 \cA_k(e)=\tfrac12|m|^2+o(1)\ \longrightarrow\ \tfrac12\ee^{-1/x}.
\]
For squeezed vacuum, the homodyne score approaches $m\cos(kY)$ in mean square. The factor $1/2$ comes from averaging the squared cosine.

A recorded random choice between settings interpolates linearly between their information values. The upper concave envelope $F_k$ of $\cA_k$ thus gives the optimal information per trial, even with feedback. The tangent in Fig.~\ref{fig:geometry}(b) again selects $e=k^2/8$. For $1\le\bar E=o(k^2)$,
\begin{equation}
 F_k(\bar E)=(4/\ee+o(1))\bar E/k^2 .
 \label{eq:high}
\end{equation}
Since $8\bar E/k^2\to0$, we need a \hyperlink{em:weak}{uniform bound}. The End Matter also treats weak squeezing in place of vacuum and \hyperlink{em:quantiles}{finite fringe strengths}.

\begin{figure*}[t]
\centering
\includegraphics[width=.94\textwidth]{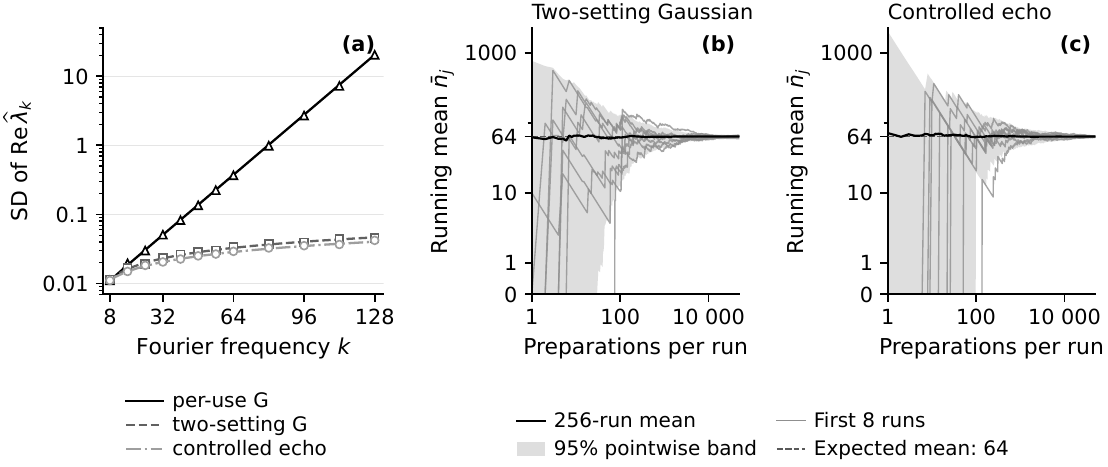}
\caption{(a) Standard deviation of the estimate of $\Re\lambda_{P_{1/2}}(k)$ at $\bar E=k$. Points summarize 1000 runs of $10^4$ trials without clipping. Lines give predictions. (b),(c) Running mean photon counts at $k=64$ for eight of 256 runs. Bands show pointwise 95\% intervals. Count axes are linear below one and logarithmic above.}
\label{fig:simulation}
\end{figure*}

The echo shifts the vacuum by $-k$ in momentum on the qubit branch $|1\rangle$ of weight $p=\min\{1/2,2h\}$. Reversing the shift imprints the phase $kX$~\cite{Tufarelli2011,Fluhmann2020,Kannan2026}, so the Pauli means satisfy $\E X_q+i\E Y_q=2\sqrt{p(1-p)}\,\lambda$. Tracing out the qubit before the reversal leaves a mixture~\cite{Everett1957}.

Measuring $X_q$ yields Fisher information $(2+o(1))h$ at $\theta=0$, a factor $\ee/2$ above Eq.~\eqref{eq:high} for this one real parameter. For complex $\lambda$, splitting trials equally between $X_q$ and $Y_q$ gives worst-case mean squared error $\sim1/(2S)$, twice the three-packet error.

In Fig.~\ref{fig:simulation}(a), the standard deviation grows exponentially for equal squeezing and as $\sqrt k$ for occasional squeezing and the echo. We can also \hyperlink{em:simulation}{match the photon means and variances}.

\textit{Optimality}---To bound the error for complex $\lambda$, we vary both cosine and sine amplitudes $u=(u_1,u_2)$~\cite{Tsang2012ZZB,Gorecki2020,BerryHall2012}. Position shifts alone suffice.

In both families below, $(\Re\lambda,\Im\lambda)$ is affine in $u$ with Jacobian $J=I+o(1)$. Any prior gives a lower bound on worst-case risk, even for biased estimators. Our prior, proportional to $(1-|u|^2/b^2)_+^2$ with $b=S^{-1/4}$, keeps fringes weak but remains broad compared with the error scale $S^{-1/2}$.

For a measurement record with Fisher matrix $F$, the van Trees inequality~\cite{Gill1995} gives
\begin{equation}
 \E|\hat\lambda-\lambda|^2\ge
 \frac{(\Tr J)^2}{\E\Tr F+24/b^2}.
 \label{eq:trees}
\end{equation}
The likelihood ratio of the record is the conditional mean at $u=0$ of the product of displacement likelihood ratios, hence a polynomial in $u$. Integration by parts with the joint score $s$ gives $\E[(\hat\lambda-\lambda)\cdot s]=\Tr J$. Cauchy--Schwarz yields Eq.~\eqref{eq:trees}, with prior contribution $24/b^2=o(S)$.

For unrestricted sensors the \hyperlink{em:bound}{End Matter} constructs a family with $J=I$. Rotating the unobserved environment preserves measurement statistics. For each coordinate we choose a rotation so that successive trials contribute orthogonal derivatives to the purification. Their squared norms sum to at most $(2+o(1))S$. Fisher information per coordinate is at most four times this sum. Thus $\Tr F\le(16+o(1))S$, giving the constant $1/4$ even with quantum memory.

For Gaussian sensors, multiply the standard normal density by $1+2u_1(\cos kx-c_k)+2u_2\sin kx$. Then $J=\operatorname{diag}((1-c_k^2)^2,1-c_k^4)$.

For position shifts, squeezed homodyne detection \hyperlink{em:gaussian}{simulates any Gaussian setting} at equal signal energy. We feed back only simulated outcomes to preserve the protocol, retaining the homodyne readings for the bound.

Each reading contributes a likelihood factor $1+u\cdot s_j$, where $s_j$ is twice the conditional mean at $u=0$ of $(\cos kX-c_k,\sin kX)$ given the setting and reading. At energy $e_j$, $|s_j|\le2(\ee^{-k^2t_{e_j}/2}+c_k)$ with $t_e=\nu_e/(1+\nu_e)\le1/3$. Hence Eq.~\eqref{eq:afi} gives $|s_j|^2\le(8+o(1))\cA_k(e_j)$ uniformly.

The scores $s_j/(1+u\cdot s_j)$ have conditional mean zero, so their information adds even with feedback. Set $B=\sum_j|s_j|^2/(1-4b)^2$. Concavity of $F_k$ and Eq.~\eqref{eq:budget} imply
\begin{equation}
 \Tr F\le\E_u B\le(8+o(1))NF_k(\bar E)\sim 32S/\ee.
 \label{eq:score}
\end{equation}
Substitution into Eq.~\eqref{eq:trees} gives the constant $\ee/8$ and proves Eq.~\eqref{eq:risk}.

\textit{Fixed confidence}---If success means landing within $\epsilon$ of $\lambda$, the size of a miss no longer matters.

Let $N_{\rm G}$ and $N_{\rm all}$ be the fewest trials each class needs to ensure $\Pr(|\hat\lambda-\lambda|\le\epsilon)\ge1-\delta$ for every $P$. For fixed $0<\delta<1/2$, as $k\to\infty$ and $\epsilon\to0$ with $1\le\bar E=o(k^2)$,
\begin{equation}
 \liminf N_{\rm G}/N_{\rm all}>\ee/2 .
 \label{eq:uniform}
\end{equation}

Set $r^2=\log(1/\delta)$. For Gaussian sensors use the same perturbed normal family with a uniform prior on $|u|\le b=\epsilon^{1/3}$. The likelihood factors imply $\Delta\log f\ge-B$ for the posterior density $f$, limiting its concentration. Comparing the \hyperlink{em:disk}{probabilities of concentric disks} gives
\begin{equation}
 \liminf h\epsilon^2 N_{\rm G}\ge (\ee/8)r^2 .
 \label{eq:disk}
\end{equation}

A collective readout encodes $\lambda$ in the center of a wave packet, then reshapes it to concentrate probability inside the success disk.

On each trial we couple vacuum to two coherent controls of amplitude $\sqrt h$ via $\exp[-ik\hat Q(\hat n_1-\hat n_2)]$. The photon number difference has variance $2h$, giving mean signal energy $\bar E$. Reversing the coupling after displacement leaves control amplitudes $\sqrt h\,\ee^{\pm ikX}$.

For each sign we retain the normalized sum mode over all trials. A balanced beam splitter and a phase shift of $-\pi/2$ on the difference mode give amplitudes $\sqrt{2S}(\Re W,\Im W)$, where $W=N^{-1}\sum_j\ee^{ikX_j}$. By coherent state overlap, replacing $W$ by $\lambda$ changes the state by at most $\sqrt{2S\E|W-\lambda|^2}\le\sqrt{2h}$ in trace distance, uniformly in $P$.

The ideal packet is $\phi(x)=\pi^{-1/2}\ee^{-|x|^2/2}$ translated by $2\sqrt S\,\lambda$. Divide the two measured positions by $2\sqrt S$ to estimate $\lambda$. At $4S\epsilon^2=r^2$, the success disk $D$ has radius $r$ and probability $1-\delta$.

We can increase this probability without knowing the center. In centered coordinates, the unitary Fourier transform gives $\hat\phi=\phi$, whereas $\widehat{\mathbf1_D\phi}$ is real, radial and negative on some annulus $A$. Otherwise Gaussian regularization of Fourier inversion at zero and monotone convergence would imply integrability, contradicting the jump at the boundary of $D$.

Reversing the sign on $A$ in Fourier space commutes with translation. By Parseval it increases the disk probability by at least $-4\int_A\widehat{\mathbf1_D\phi}\,\hat\phi>0$. By continuity, some $r'<r$ still gives success above $1-\delta$ as the trace distance vanishes. Thus $N_{\rm all}\le\lceil r'^2/(4h\epsilon^2)\rceil$. Equation~\eqref{eq:disk} gives $\liminf N_{\rm G}/N_{\rm all}\ge(\ee/2)(r/r')^2$.

\textit{Momentum kicks}---A kick $P'$ translates all three packets [Fig.~\ref{fig:geometry}(a)]. In position space it contributes only a phase $\ee^{iP'q}$. How can kicks make sensing harder if position statistics stay unchanged?

With vacuum input, homodyne detection sums over all momentum pairs separated by $k$. For position shifts alone, a receiver can select pairs near $\pm k/2$ with relative phase $kX$. The tails have comparable amplitudes over a width of order $1/k$, giving usable weight of order $\ee^{-k^2/4}/k$. An unknown kick moves the midpoint to $P'$.

For arbitrary displacements, $0<\epsilon\le1/8$ and $\bar E\ge0$,
\begin{equation}
 N_{\rm all}\asymp_\delta N_{\rm G}\asymp_\delta
 \frac{\epsilon^{-2}}{\min\{1,\ee^{-k^2/2}+\bar E/k^2\}},
 \label{eq:main}
\end{equation}
where $\asymp_\delta$ denotes equality up to factors depending only on $\delta$. For position shifts alone the Gaussian cost is unchanged, but unrestricted sensors need only
\begin{equation}
 N_{\rm axis}\asymp_\delta
 \frac{\epsilon^{-2}}{\min\{1,\ee^{-k^2/4}/(1+k)+\bar E/k^2\}}.
 \label{eq:axis}
\end{equation}
At zero budget, removing kicks halves the exponent. The \hyperlink{em:axis}{End Matter} gives a receiver akin to two-aperture interferometry~\cite{Sajjad2024} and a matching bound. The lower-bound exponent follows from Eq.~(S55) of Baiju \emph{et al.}~\cite{Baiju2026} as $\sigma_\beta\to0$ at $V_r=1$, $k=2\sqrt2|\beta_0|$. Equation~\eqref{eq:axis} adds the prefactor up to constants and the energy dependence.

For Eq.~\eqref{eq:main}, choose between vacuum and occasional squeezing. By Hoeffding's inequality, $O(\epsilon^{-2}\log(1/\delta))$ strongly squeezed trials suffice. With only a mean cap $E$ per Gaussian setting, the cost scales as $\epsilon^{-2}\exp(k^2\nu_E)$ at fixed confidence. At $\bar E=k$, any additional cap $E=o(k^2)$ rules out linear Gaussian cost [Eq.~\eqref{eq:joint}].

\textit{Lower bound with kicks}---For $\bar E\ge1$, equiprobable shifts $\pm a$ suffice~\cite{Gorecki2022}. As $a$ varies between $(\pi/2\pm2\epsilon)/k$, any test probability has derivative bounded by $\sqrt{N(2\bar E+1)}$ (Lemma~B2 of Ref.~\cite{Gorecki2025}). The $+1$ obscures the vacuum contribution.

To resolve it, we test the sign of a fringe. Let $f_\pm(x)=b(x)[1\pm\eta\cos(kx)]$, where $b$ is uniform on $[-L,L]$ spanning whole periods and $\eta=5\epsilon/2$. The targets $\pm\eta/2$ differ by more than $2\epsilon$. The $\chi^2$ bound on relative entropy gives at most $4\eta^2$ per draw, so even direct sampling needs $\Omega_\delta(\epsilon^{-2})$ trials.

Independent Gaussian kicks of variance $1/(4d^2)$ suppress position coherences. For small $d$ and large $L$, the channel approximately \hyperlink{em:dilation}{measures a position $y$ and prepares a narrow packet there}. The measurement has operator density
\begin{equation}
 b(y)H_\pm,\quad H_\pm=I\pm\eta C_y,\quad
 C_y=\cos[k(y-\hat Q)] .
 \label{eq:povm}
\end{equation}

We bound how quickly two initially identical states can lose overlap under these channels.

A fringe couples momenta separated by $k$. Let $\Pi_M$ project onto photon levels $0$ through $M$. For $t>0$,
\begin{equation}
 \|\Pi_M\ee^{-ik\hat Q}\Pi_M\|\le\ee^{2tM-k^2\tanh(t)/4}.
 \label{eq:mehler}
\end{equation}
Insert $\ee^{-t\hat n}$ on both sides of $\ee^{-ik\hat Q}$. For endpoints $x,y$, Mehler's formula gives a Gaussian intermediate position with mean $(x+y)/(2\cosh t)$ and variance $\tanh(t)/2$. Up to unitary factors this leaves $\ee^{-k^2\tanh(t)/4}\ee^{-2t\hat n}$. Removing the filters on the subspace costs at most $\ee^{2tM}$.

Split the signal into vacuum, levels $1$ through $M=\lfloor k^2/16\rfloor$, and higher levels. The vacuum fringe is at most $\ee^{-k^2/4}$. Equation~\eqref{eq:mehler} at $t=1$ bounds the compression to $\Pi_M$ by $\ee^{-ck^2}$ for some $c>0$. The higher levels carry probability at most $16\langle\hat n\rangle/k^2$.

Interference with vacuum can scale as the square root of an excited population. To bound the overlap loss by the population itself, we assign each cross term to the higher energy sector~\cite{Tsang2021,Tsang2023}. Write $C_y=B+B^\dagger$, taking the upper blocks of $C_y$ and half its diagonal blocks in $B$. The three block columns have norms at most $\ee^{-k^2/4},\ee^{-ck^2},1$, respectively.

Since $C_y$ is a contraction, row $i$ contributes at most $\|v_i\|^2/4+\sum_{j>i}\|v_j\|^2$ to $\|Bv\|^2$. Hence $\|B\|\le3/2$.

In the approximate dilation $a_d(x-y)\sqrt{b(y)}[\sqrt{H_\pm}\psi](q)$ derived from Eq.~\eqref{eq:dilate}, replace $\sqrt{H_\pm}$ by
\begin{equation}
 R_\pm=\frac1{\sqrt2}\binom{I\pm2\eta B}{\sqrt{I-4\eta^2 B^\dagger B}} .
 \label{eq:factor}
\end{equation}
Since $2\eta\|B\|<1$ and $R_\pm^\dagger R_\pm=H_\pm$, the environment isometry $R_\pm H_\pm^{-1/2}$ acts on both exact and approximate dilations. Averaging $R_+^\dagger R_-$ over $y$ cancels the linear terms. The resulting approximate dilations $W_\pm$ satisfy
\begin{equation}
 I-W_+^\dagger W_-=4\eta^2\E_y B^\dagger B
 \le C\eta^2(\ee^{-k^2/2}I+\hat n/k^2)
 \label{eq:key}
\end{equation}
by Cauchy--Schwarz across columns, $\ee^{-2ck^2}=O(k^{-2})$ and $\Pi_M-\Pi_0\le\hat n$.

Even with quantum memory, one use of the exact dilations $V_\pm$ changes the overlap of the purified inputs $\psi_\pm$ by~\cite{Mitchison2002,HasenoehrlWolf2022,Wilde2020Amortized}
\begin{equation}
 -\langle\psi_+|(I-V_+^\dagger V_-)|\psi_-\rangle .
 \label{eq:overlap}
\end{equation}
We substitute $W_\pm$ only in this expression, on the actual inputs, with vanishing error. Positivity in Eq.~\eqref{eq:key} bounds the magnitude by the average of the two diagonal expectations.

Summing over trials and using Eq.~\eqref{eq:budget} bounds the final overlap loss $|1-z|$ by $CN\eta^2(\ee^{-k^2/2}+\bar E/k^2)+o(1)$. Testing requires $1-2\delta\le\sqrt{1-|z|^2}\le\sqrt{2|1-z|}$. Taking $d\to0$ and $L\to\infty$ at fixed $N,k,\bar E$ proves Eq.~\eqref{eq:main}.

\textit{A strict photon cutoff}---The probes in Fig.~\ref{fig:strategies}(b),(c) allow arbitrarily many photons~\cite{BranfordRubio2021,WildeWinter2014}. Replace Eq.~\eqref{eq:budget} by confinement to $\Pi_M$. For arbitrary displacements the trial count is set by the best fringe contrast $w_M$,
\begin{equation}
 N_{\rm cut}\asymp_\delta\frac{\epsilon^{-2}}{w_M^2},\qquad
 w_M=\max_{\substack{\Pi_M\psi=\psi\\\|\psi\|=1}}
 |\langle\psi|\ee^{-ik\hat Q}|\psi\rangle|.
 \label{eq:cut}
\end{equation}
Position readout on a maximizing probe suffices by Eq.~\eqref{eq:contrast}.

For the lower bound, encode the unknown sign in a coin toss. Since $\|\Pi_M C_y\Pi_M\|\le w_M$, the compressed measurement in Eq.~\eqref{eq:povm} remains positive at strengths $\pm1/w_M$. Choosing between them independently with mean sign $\pm\eta w_M$ reproduces strength $\pm\eta$.

Extend both measurements arbitrarily off the subspace. Replacing uses from last to first preserves the actual inputs, with vanishing total error at fixed $N,M$. Data processing bounds the record divergence by the coin divergence $O(N\eta^2 w_M^2)$.

Two phase space disks of radius $\sqrt{2M+1}$ separated by $k$ touch at $2M+1=k^2/4$. Similar overlaps arise for trapped fermions~\cite{Vignolo2001,Forrester2021}. The \hyperlink{em:edge}{End Matter} shows that at fixed accuracy and confidence the cost stays bounded for $M\ge k^2/8-a k^{2/3}$ with fixed $a>0$. It diverges if $(k^2/8-M)/k^{2/3}\to\infty$, exponentially in $k^2$ for a fixed fractional shortfall.

\textit{Counting photons}---The probability of using the bright setting in Fig.~\ref{fig:strategies}(b) at least once in $\lceil k\rceil$ independent trials tends to $1-\ee^{-8}$.

All photons in a trial probe one draw. In passive interferometry $n$ photons transform under $u^{\otimes n}$ on $\operatorname{Sym}^n(\mathbb C^d)$~\cite{Migdal2014,Hyllus2010,Giovannetti2006,Berry2009}. Peak and average costs also differ in computation. Watrous~\cite{Watrous1999} counts space on every configuration of nonzero weight. Ambainis~\cite{Ambainis2012} distinguishes maximum and root-mean-square running times.

Unequal allocation occurs in interferometry~\cite{RivasLuis2010,Conlon2026} and communication~\cite{Noh2020}. Corollary~1 of Baiju \emph{et al.}~\cite{Baiju2026} uses $k^2/8+O(1)$ photons. Adding vacuum trials to the two-mode protocol of Oh \emph{et al.}~\cite{Oh2024} likewise gives linear cost at $\bar E=k$. For continuous signals~\cite{Mele2026Continuous} we can \hyperlink{em:blocks}{skip entire blocks}.

Mean energy need not bound local Fisher information. Proposition~1 of Wang \emph{et al.}~\cite{Wang2026Resource} assumes bounded $\langle G^2\rangle/\langle |G|\rangle^2$ for a shifted generator $G$. For Gaussian unitaries on thermal probes of occupation $t>0$, Prabhu \emph{et al.}~\cite{Prabhu2026} find displacement information concave in energy. Information about random-phase intensity grows quadratically in energy at zero intensity.

Select energy $e$ with probability $(\bar E-t)/(e-t)$ and use thermal probes otherwise. Record the choice. At fixed $\bar E>t$, local intensity information diverges as $e\to\infty$, yet the probability of selecting $e$ in any fixed number of trials vanishes.

For a prescribed Fourier component, concentrating the photon budget removes the exponential separation. Three interfering packets still reduce the minimax mean squared error by a factor $\ee/2$. The trial advantage at fixed confidence is strictly larger. Its exact value remains open.

\section*{AI Use Disclosure}
At the corresponding author's direction, OpenAI Codex (GPT-6) assisted with the writing and simulations.

\bibliography{references}
\onecolumngrid
\clearpage
\twocolumngrid
\section*{End Matter}
\newcommand{\emtopic}[2]{\par\hypertarget{em:#1}{\textit{#2}}---}

\emtopic{disk}{Gaussian success probability}After inverting the target map, a successful estimate $z$ satisfies $|z-u|\le d=\epsilon/(1-c_k^2)^2$. Put $R=\epsilon^{2/3}$. If the disk of radius $R$ about $z$ crosses the prior boundary, success requires $u$ within $R+d$ of that boundary. This has probability $\le2(R+d)/b=o(1)$.

Inside the prior, $f\propto\prod_j(1+u\cdot s_j)$ gives $\Delta\log f\ge-B$, so $f(u)\ee^{B|u-z|^2/4}$ is subharmonic. For the circular mean $m(t)$ of $f$ about $z$ at radius $\sqrt t$, $m(t)\ee^{Bt/4}$ is nondecreasing. Map $[0,R^2]$ onto $[d^2,R^2]$ by $T(t)=d^2+(1-d^2/R^2)t$. Integrating $m(T(t))\ge\ee^{-Bd^2/4}m(t)$ places a fraction $\ge(1-d^2/R^2)\ee^{-Bd^2/4}$ of the disk mass outside radius $d$. Jensen's inequality gives $\delta\ge\exp(-d^2\E B/4)-o(1)$, proving Eq.~\eqref{eq:disk} via Eq.~\eqref{eq:score}.

\emtopic{dilation}{Broad momentum kicks}With output $x$ and environment $(y,q)$, the channel has dilation
\begin{equation}
 a_d(x-y)\sqrt{f_\pm(y-q)}\,\psi(x-y+q),
 \label{eq:dilate}
\end{equation}
where $a_d^2$ is the centered Gaussian density of variance $d^2$. Tracing out $y,q$ gives dephasing $\ee^{-(x-x')^2/(8d^2)}$. Replace $\psi(x-y+q)$ by $\psi(q)$ and $b(y-q)$ by $b(y)$. Translation and interval overlap bound the norm errors by $d\|\hat P\psi\|$ and $\sqrt{(1+\eta)\langle|\hat Q|\rangle/L}$. Both vanish as $d\to0$, $L\to\infty$ uniformly at bounded signal energy, even with memory.

\emtopic{quantiles}{A fixed Gaussian envelope}Testing $\theta=\pm\eta$ in Eq.~\eqref{eq:fringe}, $0<\eta\le1$, with errors at most $\delta$ requires
\begin{equation}
 N\geq\frac{(1-2\delta)^2 k^2}{64\eta^2(2\bar E+1)} .
 \label{eq:fixed}
\end{equation}
See Ref.~\cite{Kannan2026}, Eqs.~(E47)--(E48) and, for $\eta=1$, (F76). At $k\ge2$, $\eta=4\epsilon$ separates targets by $\eta(1-c_k)^2(1+c_k)>2\epsilon$, giving $N=\Omega_\delta(k/\epsilon^2)$ at $\bar E=k$.

To prove Eq.~\eqref{eq:fixed}, let $\phi$ be the standard normal density and $J_k(x)=\int_{-\infty}^x\phi(v)(\cos(kv)-c_k)\dd v$. Integration by parts gives $\partial_k J_k+kJ_k=\phi(x)\sin(kx)$, so $|J_k|\leq\phi(x)\int_0^k \ee^{-(k^2-r^2)/2}\dd r\leq2\phi(x)/k$. For $\tilde f_\theta=\phi(1+\theta h_k)$ with quantile function $T_\theta$, implicit differentiation gives
\begin{equation}
 \|\partial_\theta T_\theta\|_2^2=\int\frac{J_k^2\dd x}{(1+c_k)^2\tilde f_\theta}\le\frac4{k^2(1-|\theta|)}.
\end{equation}
Integration gives $D=\|T_\eta-T_{-\eta}\|_2\le8(1-\sqrt{1-\eta})/k\le8\eta/k$, including $\eta=1$ by quantile continuity and Fatou's lemma.

Use the same uniform $s$ and Gaussian $p$ for both signs in $\ee^{ip\hat Q}\ee^{-iT_\theta(s)\hat P}$. The quantile gap is odd about $1/2$, so $V_+^\dagger V_-=\E_s\cos[(T_\eta-T_{-\eta})\hat P]$. Thus $0\le I-V_+^\dagger V_-\le D^2(2\hat n+I)/2$. Equation~\eqref{eq:overlap} gives $(1-2\delta)^2\le ND^2(2\bar E+1)$.

\emtopic{axis}{Interference between momenta}Use the weighted shift $A=\ee^{ik\hat Q}[2\cosh(k(\hat P+k/2))]^{-1}$, inspired by imaging scores~\cite{Gong2026,Tsang2026}. Pairing momenta $u\pm k/2$ in $\pi^{-1/4}\ee^{-p^2/2-ipX}$ and averaging gives $\langle A\rangle=B\lambda$ and $\langle A^\dagger A+AA^\dagger\rangle=B$, where
\begin{equation}
 B=\frac{\ee^{-k^2/4}}{2\sqrt\pi}\int\frac{\ee^{-u^2}}{\cosh(ku)}\dd u
 \sim\frac{\sqrt\pi}{2k}\ee^{-k^2/4}
\end{equation}
by dominated convergence after setting $v=ku$, since $\int_{\mathbb R}\dd v/\cosh v=\pi$. Also $B(0)=1/2$. The Hermitian parts have second moments summing to $B/2$. Measuring them separately and dividing by $B$ takes $O_\delta(\epsilon^{-2}/B)$ trials by Chebyshev. Use squeezing if it takes fewer trials.

\emtopic{bound}{Information with quantum memory}For $k\ge2$ take real normalized $w$ with Fourier support $[-1/(2k),1/(2k)]$. Set $M=1+2u_1\cos kx+2u_2\sin kx$, $|u|\le b\le1/4$. The support of $\widehat{w^2}$ ensures $w^2 M$ integrates to one and $\lambda=u_1+iu_2$. A dilation $V$ attaches $\sqrt M v_p$ to momentum $p$, with $v_p(x)=w(x)\ee^{-ipx}$. For Fourier kernel $\ee^{isx}/\sqrt{2\pi}$, $D=i\partial_x$ acts as $s$ and $T=\ee^{ikx}$ shifts $s$ to $s-k$.

Choose $0\le\ell\le1$ with $\ell(t)+\ell(1-t)=1$. Set $A=T\ell(D/k)$, $B=T^\dagger\ell(-D/k)$, $L_1=A+B$, $L_2=i(B-A)$. Since $B^\dagger=T\ell(1-D/k)$, we have $L_j+L_j^\dagger=\partial_j M$. At $u+t e_j$ rotate the environment by $\exp[tM^{-1/2}(L_j-L_j^\dagger)M^{-1/2}/2]$, evaluating $M$ at $u$~\cite{Escher2011,Demkowicz2012}.

The derivative $\dot V_j$ attaches $M^{-1/2}L_jv_p$. Disjoint bands of $v_p,Av_p,Bv_p$ give $V^\dagger\dot V_j=0$, so $\|\partial_j(V\Phi)\|^2=\|\partial_j\Phi\|^2+\|\dot V_j\Phi\|^2$ for input $\Phi$. Purified controls preserve derivative norms. Using a separate purification per coordinate bounds $F_{jj}$ by four times the sum of these increments~\cite{BraunsteinCaves1994,Gorecki2025}, each at most $\E_p\|L_jv_p\|^2/(1-2b)$ under the actual momentum law.

For Eq.~\eqref{eq:risk}, take $k>9$, set $a=1/\sqrt k$ and clip $\ell(t)=(t-a)/(1-2a)$ to $[0,1]$. Then
\begin{equation}
 \|L_jv_p\|^2\le\frac{p^2\mathbf1_{|p|\ge r}}{k^2(1-2a)^2},\qquad r=\sqrt k-1 .
\end{equation}
Indeed $|s-p|\le1/(2k)$ implies $(|s|-\sqrt k)_+\le|p|$. Set $\chi=\sin\theta(p)$, $\xi=\cos\theta(p)$ with $\theta=0$ for $|p|\le r/2$, $\theta=\pi/2$ for $|p|\ge r$ and $|\theta'|=O(1/r)$. On $\operatorname{supp}\chi$, $1\le4p^2/r^2$. Expanding the quadratic forms gives
\begin{equation}
 (1-4/r^2)\hat P^2\mathbf1_{|\hat P|\ge r}
 \le2\chi\hat n\chi+2\xi\hat n\xi=2\hat n+|\theta'|^2.
\end{equation}
Summing over trials using Eq.~\eqref{eq:budget} as $b\to0$ gives $F_{jj}\le(8+o(1))S$.

For Eq.~\eqref{eq:axis} take a unit step at $1/2$ with $\ell(1/2)=1/2$. Then $\|L_jv_p\|^2\le\mathbf1_{|p|\ge k/2-1/(2k)}$. The vacuum tail is $O(\ee^{-k^2/4}/k)$. Orthogonal to vacuum, $\hat P^2\le3\hat n$ as forms. The triangle inequality gives $F_{11}=O(N(\ee^{-k^2/4}/k+\bar E/k^2))$. Integrate the test probability derivative, bounded by $\sqrt{F_{11}}/2$, between $u_1=\pm2\epsilon$ at $u_2=0$. Direct sampling supplies the remaining bound and suffices for $k<2$.

\emtopic{edge}{Overlap at the photon cutoff}For $T=\Pi_M\ee^{-ik\hat Q}\Pi_M$, polarization gives $w_M\le\|T\|\le2w_M$. For $\Delta=k^2/8-M>0$ take $t=\sqrt{8\Delta}/k$. Then $\tanh t\geq t-t^3/3$ gives $w_M\leq\exp[-8\sqrt2\Delta^{3/2}/(3k)]$.

Translating by $k/2$ expresses $\|T\|$ as the norm of the product of projections onto $(\hat P\pm k/2)^2+\hat Q^2\le2M+1$. At $M=\lfloor k^2/8-a k^{2/3}\rfloor$, the squeezing $\hat Q\mapsto k^{1/3}\hat Q$, $\hat P\mapsto k^{-1/3}\hat P$ gives $\hat Q^2\pm\hat P+k^{-4/3}\hat P^2\le-2a+o(1)$.

By translation invariance and density, Schwartz functions form a core for $\hat P$ (Corollary~5.3 of Ref.~\cite{Teschl2009}). Both $U=\ee^{i\hat Q^3/3}$ and $U^\dagger$ preserve this core. Thus $\hat Q^2\pm\hat P=U^{\mp1}(\pm\hat P)U^{\pm1}$ share it and have no eigenvalues. After subtracting the threshold, convergence on the core implies strong resolvent convergence, hence strong convergence of the projections and their products (Lemmas~6.36 and 6.39 of Ref.~\cite{Teschl2009}). Up to unitaries the limiting product is $\mathbf{1}_{\hat P\leq-2a}U^2\mathbf{1}_{\hat P\geq2a}$. By the Airy integral its kernel is $2^{-1/3}\operatorname{Ai}((p'-p)/2^{1/3})>0$ for $p\le-2a$, $p'\ge2a$. Lower semicontinuity gives $\liminf w_M>0$, also for larger cutoffs by monotonicity.

\emtopic{gaussian}{Gaussian measurements}Raw outcomes are $aX+bP'+c+\xi$ with centered Gaussian noise independent of $Z$ and covariance $V$. Discard noiseless combinations, constant by continuity of translates. At energy $e$ the signal covariance has trace $\le2e+1$ and determinant $\ge1/4$. Thus $a^TV^{-1}a\le4\Var(\hat P)\le1/\nu_e$ even with idlers~\cite{BraunsteinCaves1994}. Adding independent noise of covariance $V-\nu_e aa^T\ge0$ to $aY+c$ reproduces the record for $P_X\otimes\delta_0$, which has the same target.

For average budget $\bar E$ and cap $E$ per setting, let $q(e)=\min\{1,\bar E/e\}$ for $e>0$, $q(0)=1$. Then
\begin{equation}
 N_{\rm G}(\bar E,E)\asymp_\delta\epsilon^{-2}/R,\qquad
 R=\max_{0\leq e\leq E}q(e)\ee^{-k^2\nu_e}.
 \label{eq:joint}
\end{equation}
Use the maximizing $e$ on $m$ of $\lceil m/q(e)\rceil$ trials, vacuum otherwise, with $m=O(\ee^{k^2\nu_e}\epsilon^{-2}\log(1/\delta))$. For the lower bound take Eq.~\eqref{eq:fringe} with $P'=0$, baseline position variance $L^2$ and $c=\ee^{-k^2L^2/2}$ replacing $c_k$. At $\theta=0$, $X|Y$ has variance $t=(L^{-2}+\nu_e^{-1})^{-1}$ and mean $m$ of variance $L^2-t$. The likelihood ratio is $1+\theta U$, where $U=(\ee^{-k^2t/2}\cos(km)-c)/(1+c)$. Thus
\begin{equation}
 \E_0 U^2=\frac{\ee^{-k^2t}(1-\ee^{-k^2(L^2-t)})^2}{2(1+c)^2}.
 \label{eq:afi}
\end{equation}
Take $\theta=\pm4\epsilon$. For large $L$ the targets differ by more than $2\epsilon$. Conditional relative entropy is at most $128\epsilon^2\E_0U^2$ by $\chi^2$ divergence. Since $t\ge\nu_e-1/(4L^2)$ and $\ee^{-k^2\nu_e}\le R(1+e/\bar E)$, summing under the positive law and letting $L\to\infty$ gives $O(N\epsilon^2R)$. At zero budget take $e=0$. Testing requires $(1-2\delta)\log[(1-\delta)/\delta]$. Together with Hoeffding this gives a factor of order $\log(1/\delta)$ in Eqs.~\eqref{eq:joint} and \eqref{eq:cut} for $\delta\le1/4$.

At $\bar E=k$, $E=o(k^2)$ forces $kR\to0$. For $e\le k$ use $\nu_e\ge\nu_k$. Otherwise $kq(e)\ee^{-k^2\nu_e}\le u\ee^{-u/12}$, $u=k^2/e\to\infty$.

At $L=1$ simulate the independent kick classically. Then $t=t_e$ and Eq.~\eqref{eq:afi} gives $\cA_k(e)$. Conditional scores are centered, so information adds. At zero the setting law averaged over trials satisfies $\E e\le\bar E$. Feasible laws are weakly compact by tightness and lower semicontinuity. An extreme maximizer uses at most two energies~\cite{Winkler1988}.

\emtopic{weak}{Optimal squeezing}Since $t_e\geq1/(8e+5)$, $\cA_k(e)\leq C \ee^{-k/8}$ for $e\le k$. For $e>k$, setting $w=k^2/(8e+5)$ gives
$\cA_k(e)/e\leq(4/k^2)w\ee^{-w}[1+O(1/k)]$ uniformly. The maximum at $w=1$ and the vacuum--$k^2/8$ mixture prove Eq.~\eqref{eq:high}.

Set $A_{\rm vac}=\cA_k(0)$ and $g(e)=\cA_k(e)-A_{\rm vac}$. Then $g(e)=\alpha\sqrt e+O_k(e)$ with $\alpha=2k^2(\ee^{-k^2/3}-\ee^{-5k^2/3})/[9(1+c_k)^2]$. Boundedness extends this globally. Jensen's inequality and a single setting give the same expansion for $F_k-A_{\rm vac}$. Replacing vacuum by weak squeezing costs only $O(e)$ in reweighting.

Let $\rho=\max_{e\ge k}g(e)/e$ and $\Delta_k=\max_{0\le e\le k}(g(e)-\rho e)$, attained at $e_h^*,e_\ell^*$, respectively. The bound above gives $\rho\sim4/(\ee k^2)$ and $e_h^*\sim k^2/8$. On $[k^{-4},k]$, $\rho e>\cA_k(e)$. On $[0,k^{-4}]$ the second derivative in $\sqrt e$ is $O(k^4A_{\rm vac})=o(\rho)$ by Eq.~\eqref{eq:afi}. Comparing quadratics yields $\Delta_k\sim\alpha^2/(4\rho)$ and $e_\ell^*\sim\alpha^2/(4\rho^2)$. For $e_\ell^*\le\bar E\le e_h^*$ the chord and supporting line bound $F_k(\bar E)-A_{\rm vac}-\rho\bar E$ between $\Delta_k(e_h^*-\bar E)/(e_h^*-e_\ell^*)$ and $\Delta_k$. For $1\le\bar E=o(k^2)$ the difference is therefore $(\ee/324+o(1))k^6\ee^{-2k^2/3}$ with the exact slope $\rho$.

\emtopic{simulation}{Photon statistics and simulations}At mean $E$, the squeezed setting of mean $e_h$ and coherent branch of mean $\mu=k^2/2$ have weights $q=E/e_h$ and $p_E=E/\mu\le1/2$, respectively. The photon variances $3Ee_h+2E-E^2$ and $E\mu+E-E^2$~\cite{Yuen1976,Glauber1963} coincide at $e_h=(k^2-2)/6$ for $0<E\le e_h$.

For Fig.~\ref{fig:simulation}(a) set $E=k$ and accept normal draws with probability $(2+h_k)/3$ (seed 20260905). For Bernoulli $J$ of mean $q$ use $J\ee^{ikY+k^2\nu_{e_h}/2}/q$ at $(e_h,q)=(k,1)$ or $(k^2/8,8/k)$. Its real part has second moment $[\ee^{k^2\nu_{e_h}}+\ee^{-k^2\nu_{e_h}}\lambda_{P_{1/2}}(2k)]/(2q)$. For $X_q/s_E$ it is $1/s_E^2$, $s_E=2\sqrt{p_E(1-p_E)}$. Subtract the squared mean and divide by $10^4$ for the estimator variances.

Panels (b),(c) use $5\times10^4$ preparations per run (seed 20260922). Active counts are twice a negative binomial of shape $1/2$ and success probability $1/(1+e_h)$ or Poisson of mean $\mu$, respectively.

\emtopic{blocks}{Continuous signals}For independent blocks of $T$ unit pulses with known boundaries~\cite{Mele2026Continuous}, use squeezed homodyne detection every $L$th block, vacuum otherwise. With $\zeta^2=8\ln(10T)$ the noise variance is $1/(2\zeta^2)$ and $e_T=(\zeta^2+\zeta^{-2}-2)/4$. Taking $L=\max\{1,\lceil e_T/\bar E\rceil\}$ preserves the active law at cost $e_T/L$.

Theorem~51 recovers a hidden parity string in $25T$ active blocks. For sign laws at total variation distance $\Delta$ with independent uniform magnitudes on $[1/2,3/2]$, Theorem~58 and Table~V use $\lceil9/[4\Delta^2(1-\ee^{-\zeta^2/4})^{2T}]\rceil=O(\Delta^{-2})$ active blocks. At fixed $\bar E>0$ the times are $O(T^2\log T)$ and $O(T\Delta^{-2}\log T)$ with success probability $\ge2/3$. Peak squeezing grows and likelihoods may be costly. Park and Oh~\cite{ParkOh2026} allow unlimited energy for local protocols without idlers when queries are disclosed later.
\end{document}